\documentclass[a4paper,11pt,twoside]{article}

\usepackage{tecniacustica2026}
\usepackage{amsmath}
\usepackage{soul}               
\usepackage{color}              
\usepackage{amssymb}            
\usepackage{algorithm}          
\usepackage{algpseudocode}      
\usepackage{booktabs}           
\usepackage{multirow}           
\usepackage{graphicx}           
\usepackage{hyperref}           
\usepackage[percent]{overpic}   

\AtBeginDocument{\selectlanguage{english}}

\title{2ZeC: Spectrally-Regularized Truncation of Impulse Responses}

\addauthor*{Fernando Marcos-Macías}{1,2,3}{fernando.marcos.macias@upm.es}
\addauthor{María Pilar Daza-Llin}{1,2,3}
\addauthor{Mateo Cámara}{1,2,3}
\addauthor{José Luis Blanco}{1,2,3}

\addaffil{1}{Signal Processing Applications Group (GAPS), Universidad Politécnica de Madrid, Spain}
\addaffil{2}{Information Processing and Telecommunications Center, Universidad Politécnica de Madrid, Spain}
\addaffil{3}{ETSI de Telecomunicación, Avda. Complutense 30, 28040 Madrid, Universidad Politécnica de Madrid, Spain}

\shortauthors{Marcos-Macías et al.}

\enableCCBY{2026}{Marcos-Macías et al.}

\begin{document}

\maketitle


\begin{abstract}
Robust impulse-response (IR) identification often produces responses with noisy leading and trailing samples that are unnecessary for accurate rendering. When retained in a finite impulse response implementation, these coefficients increase storage, computational cost, and delay, and may complicate tasks such as inverse filtering. This paper presents Two-sided Zeno's Crop (2ZeC), an application-agnostic post-processing algorithm that truncates measured or generated IRs without access to the system under test. 2ZeC alternately advances two temporal boundaries and accepts a crop only when the normalized $p$-norm error between the original and cropped magnitude spectra remains below a prescribed tolerance. A coarse-to-fine, stride-halving search limits the computational cost and favors delay reduction. Experiments on synthetic FIR filters and measured room impulse responses show that the spectral tolerance is the dominant hyperparameter and that the $\ell_\infty$ norm is an efficient default. Compared with cumulative- and sliding-window-energy baselines, 2ZeC achieves a better balance between length reduction and synthesis error. In room-response equalization, it retains, on average, 24\% of the original RIR length and reduces a representative inverse-filter delay from approximately 200 to 28~ms while largely preserving the equalizer response. 
MATLAB and Python implementations of the algorithm are provided for reproducibility purposes and to facilitate adoption: \url{https://github.com/fermarcosmac/2ZeC.git}.
\end{abstract}

\keywords{impulse response truncation, FIR filtering, system identification, spectral error, room-response equalization}

\finportada

\section{Introduction}
\label{sec:intro}

Impulse responses (IRs) provide a direct time-domain representation of linear time-invariant (LTI) systems and also serve as building blocks in structured nonlinear and adaptive models, including Volterra--Wiener formulations. In audio engineering and acoustics, they underpin applications such as head-related impulse responses (HRIRs) \cite{SONICOMDataset}, room impulse responses (RIRs) \cite{Cecchi2018}, and block-based modeling and predistortion of power amplifiers and loudspeakers \cite{Rebillat2011}. More recently, IR-based representations have also gained renewed attention in deep-learning applications, including generative audio synthesis \cite{Ratnarajah2022}, HRTF personalization \cite{10887566}, and acoustic feature extraction \cite{Yu2021}.


IRs are commonly estimated from input--output measurements using, among others, regularized least squares, maximum-length or orthogonal periodic sequences, and synchronized swept sines \cite{Sundstrom2024,Schroeder1979,Carini2019,Novak2015}. Robust identification generally favors long, informative measurements to reduce the influence of noise and nonlinear distortion \cite{JLBM2018}. However, when the resulting response is implemented directly as a finite impulse response (FIR) filter, noisy leading and trailing samples increase storage and rendering cost, may introduce unnecessary delay, and add degrees of freedom that complicate inverse filtering. FIR models are attractive because their coefficients are directly given by the measured samples, but their efficiency therefore depends strongly on retaining only the effective temporal support of the response.

Determining that support without access to the system under test remains a recurring practical problem. Existing approaches estimate IR length and delay through relative entropy \cite{Shamsi2023}, optimize the length of the measurement signal itself \cite{Nakahara2022}, or construct lower-dimensional representations from sets of responses \cite{Huang2023}; these methods may require additional measurements, substantial computation, or representations that are not directly usable for FIR rendering. Lighter post-processing strategies rely mainly on energy criteria, including memory-bound estimation \cite{JLBM2018} and cumulative-energy truncation \cite{MIRACLEDataset}, while other applications adopt setup-dependent heuristics or theoretical upper bounds \cite{SONICOMDataset,Ratnarajah2022}. Such criteria are useful in their intended settings, but they do not provide a general post-processing rule for reducing FIR length under explicit control of spectral distortion. 

We propose \textbf{Two-sided Zeno's Crop} (\textbf{2ZeC}), an application-agnostic post-processing algorithm for truncating already measured or generated IRs. In downstream tasks, it can be used as a preprocessing stage. 2ZeC alternately removes samples from both ends of the response and accepts a crop only when the change in the magnitude spectrum remains below a prescribed $p$-norm tolerance. A coarse-to-fine, stride-halving search makes the procedure efficient, while the two-sided strategy favors removal of the irrelevant late tail and delay reduction. We evaluate the method on synthetic FIR data and measured room impulse responses, analyze its hyperparameters, compare it with energy-based truncation methods, and demonstrate its use as a preprocessing step for room-response equalization.

\begin{figure*}[t]
\centering
\includegraphics[width=1\textwidth]{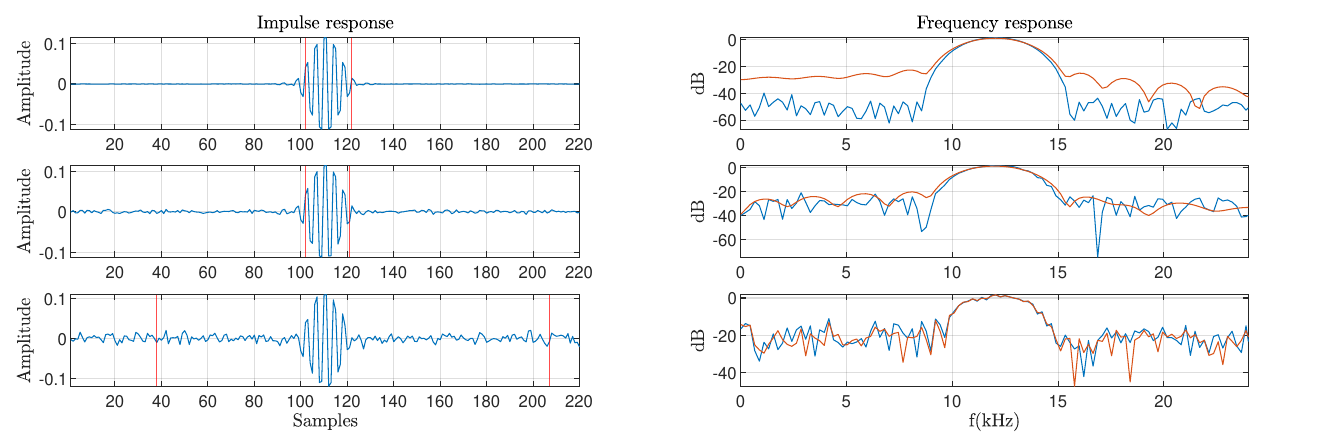}
\caption{Example of 2ZeC truncation for a synthetic band-pass IR at
SNRs of 40~dB (top), 20~dB (middle), and 10~dB (bottom).
The left panels show the time-domain IRs and truncation limits,
whereas the right panels compare the magnitude spectra of the
original (blue) and cropped (red) responses.}
\label{fig:2ZeC_example_synthetic}
\end{figure*}

\section{Problem Statement and the 2ZeC Algorithm}
\label{sec:problem_statement}
We assume that an identified discrete-time IR $\bar{h}[n]$ is already available, independently of the excitation and estimator used:
\begin{equation}
    \bar h[n]=h[n]+\nu[n],\qquad n=1,\ldots,\bar L ,
    \label{eq:measurement_model}
\end{equation}
where $\nu[n]$ denotes the identification error, which is assumed to be additive and need not preserve the statistics of the measurement noise \cite{JLBM2018,Nakahara2022}. Even when the underlying system $h[n]$ is causal, the measured response may contain a non-negligible pre-onset region due to measurement and propagation delays. 
Cropping both ends can therefore remove this explicit delay and the
irrelevant late tail. When the absolute propagation delay is relevant
to the application, the removed temporal offset must be retained
separately.
For a candidate interval $[s_0,s_1]$, let
\(
h_c=\bar h[s_0:s_1]
\)
denote the cropped response. Its retained length, or \textit{crop
ratio}, is
\begin{equation}
    \varepsilon= ({s_1-s_0+1})/{\bar L}. 
    \label{eq:crop_ratio}
\end{equation}
Two lightweight reference strategies are considered. The \textsc{Miracle} rule retains 99.9\% of the cumulative energy, rounds the final index to a power of two, and does not crop the leading region \cite{MIRACLEDataset}. Sliding-Window Energy Detection (SWED) instead selects the interval whose local energy exceeds a noise-dependent threshold \cite{JLBM2018}; its window length, overlap, and threshold regularization affect both resolution and robustness. For the purposes of our comparison, we use 8-sample windows with $50\%$ overlap, and compute the energy threshold as $\lambda = 10 \log_{10} \left( \frac{1/(2\,\bar{L})}{1+\text{SNR}_{\text{lin}}} \right)$.
%

2ZeC replaces the temporal-energy criterion with spectral fidelity. Let $\bar H[k]$ and $H_c[k]$ be equal-length DFTs of the original and zero-padded cropped responses, evaluated over a frequency band $\Omega$. See Fig. \ref{fig:2ZeC_example_synthetic} for an example. A crop is admissible when
\begin{equation}
    d_p(h_c,\bar h)
    =
    \frac{
    \left\|\,|\bar H[k]|-|H_c[k]|\,\right\|_{p,\Omega}}
    {\left\|\,|\bar H[k]|\,\right\|_{p,\Omega}}
    \leq \tau ,
    \label{eq:spectral_criterion}
\end{equation}
where $p$ controls the spectral error metric and $\tau$ is the \emph{spectral tolerance}. The target problem is therefore
\begin{equation}
    \min_{s_0,s_1}\ \varepsilon
    \quad\text{subject to}\quad
    d_p\!\left(\bar h[s_0:s_1],\bar h\right)\leq\tau ;
    \label{eq:optimization_problem}
\end{equation}
2ZeC performs an alternating coarse-to-fine search for a short feasible interval, without a guarantee of finding the global solution of \eqref{eq:optimization_problem}. See Algorithm \ref{alg:2zec} for a pseudocode description.

\begin{algorithm}[t]
\small
\caption{Two-sided Zeno's Crop (2ZeC)}
\label{alg:2zec}
\begin{algorithmic}[1]
\Require IR $\bar h$, norm $p$, tolerance $\tau$, band $\Omega$
\State Set $s_0=1$, $s_1=\bar L$
\State Set $q_l=q_r=\max\{1,\lfloor\bar L/4\rfloor\}$
\While{$q_l\geq1 \lor q_r\geq1$}
    \For{$s\in\{s_0,s_1\}$}
        \If{$q_s\geq1$}
            \State Propose moving boundary $s$ inward by $q_s$
            \If{the candidate interval is valid and
            \eqref{eq:spectral_criterion} holds}
                \State Accept the new boundary
            \Else
                \State Reject it and set
                $q_s\gets\lfloor q_s/2\rfloor$
            \EndIf
        \EndIf
    \EndFor
\EndWhile
\State \Return $h_c=\bar h[s_0:s_1]$
\end{algorithmic}
\end{algorithm}
The two boundaries---$s_0$, $s_1$---are initialized at the extremes of $\bar h$ and move inward through a coarse-to-fine search. Whenever a proposed crop violates \eqref{eq:spectral_criterion}, the corresponding stride is halved. The search stops when neither boundary can advance. Starting from the left introduces a small forward-pruning bias that favors delay reduction. Each candidate evaluation requires an $\bar L$-point FFT and therefore
costs $O(\bar L\log\bar L)$. The total cost is
$O(N_{\mathrm{eval}}\bar L\log\bar L)$, where
$N_{\mathrm{eval}}$ depends on the accepted and rejected boundary
updates. In practice, stride halving keeps this number small, although
the resulting cost remains higher than for the $O(\bar L)$ energy baselines. 
The frequency band $\Omega$ may be selected from the measurement bandwidth or set to $[0,f_s/2]$ when no prior bandwidth information is available.
Reference MATLAB and Python implementations are available at \url{https://github.com/fermarcosmac/2ZeC.git}.

\section{Experimental Setup}
\label{sec:experiments}

The \textbf{synthetic dataset} contains 144 equiripple FIR filters obtained from four lengths (50, 100, 150, and 200 samples), three filter types (low-, high-, and band-pass), four normalized bandwidths, and three passband-ripple values. Each response is padded on both sides so that the ideal \textit{crop ratio} is $\varepsilon=0.2$, and white noise is added at SNRs from 10 to 50~dB. \textbf{Real-data} experiments use the 2,310 RIRs of the dEchorate dataset \cite{dEchorateDataset}. The responses were measured at 48~kHz through exponential-sweep deconvolution over approximately 100~Hz--14~kHz. Their conservative recording duration---10 s---leaves substantial leading and trailing regions. The relevant passband is assumed to be known for synthetic data, whereas real data uses $\left[ 0, f_s/2 \right]$.

For each IR, a common wideband MLS sequence---2 s long and amplitude-normalized to $\pm 1$---is convolved with the original $\bar h$ and the cropped $h_c$. 
The outputs are delay-aligned---via cross-correlation---and their mean-squared error (MSE) is used as the synthesis error. We also report \textit{crop ratio} $\varepsilon$ and a normalized delay, where 1 means that no leading delay was removed. The hyperparameter study considers SNRs from 0 to 90~dB, whereas the controlled comparison with the baselines reports results from 10 to 50~dB. We also vary $p$ and $\tau$ on both datasets. The synthetic data then provide a controlled comparison with SWED and \textsc{Miracle}; the real RIRs support the equalization use case.

\begin{table*}[t]
    \centering

    \begin{minipage}[t]{0.485\textwidth}
        \centering
        \includegraphics[width=\linewidth]
        {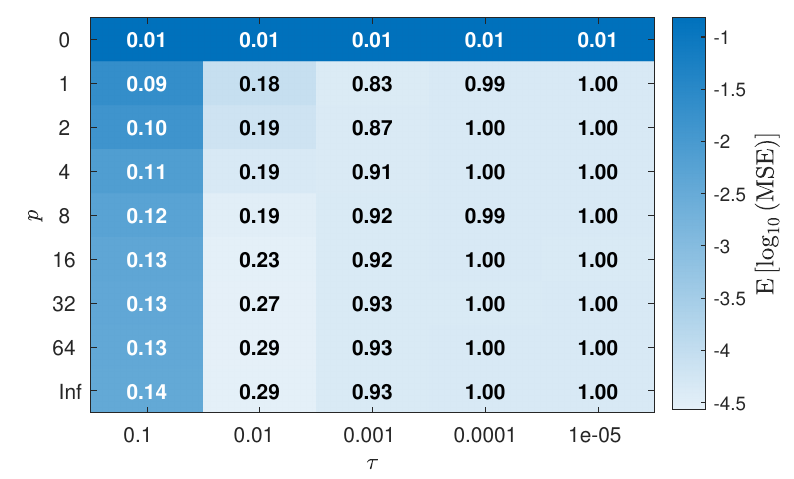}
        \vspace{-3mm}

        \textbf{(a) Synthetic dataset}
    \end{minipage}
    \hfill
    \begin{minipage}[t]{0.485\textwidth}
        \centering
        \includegraphics[width=\linewidth]
        {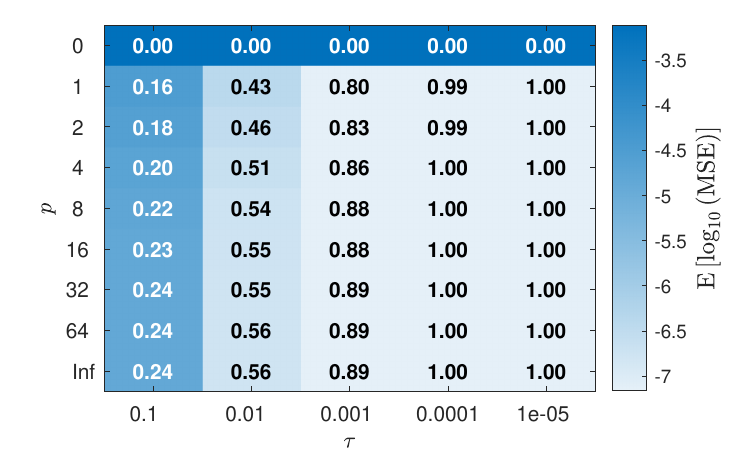}
        \vspace{-3mm}

        \textbf{(b) dEchorate RIR dataset}
    \end{minipage}

    \caption{Hyperparameter analysis for
    (a) synthetic dataset for an SNR of 40 dB and (b) dEchorate RIR dataset.
    In both panels, the color of each cell represents the average delay-aligned synthesis $\log_{10}(\text{MSE})$,
    while the displayed value is the average crop ratio
    $\varepsilon$.} \vspace{-.5cm}
    \label{fig:hyperparam_SNR40}
\end{table*}

\begin{figure}[b]
    \centering

    \begin{minipage}[c]{0.56\textwidth}
        \centering
        \begin{overpic}[width=\linewidth]{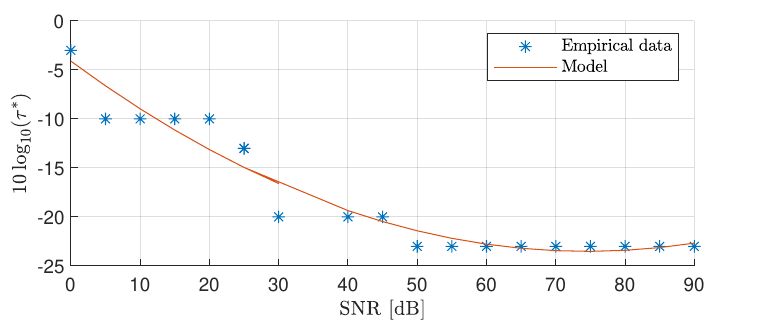}
            \put(99,45){%
                \makebox(0,0)[tr]{%
                    \colorbox{white}{\textbf{\large A}}%
                }%
            }
        \end{overpic}
    \end{minipage}
    \hfill
    \begin{minipage}[c]{0.40\textwidth}
        \centering
        \begin{overpic}[width=\linewidth]{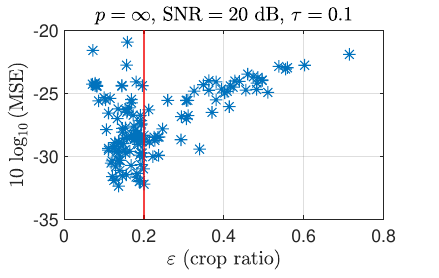}
            \put(95,65){%
                \makebox(0,0)[tr]{%
                    \colorbox{white}{\textbf{\large B}}%
                }%
            }
        \end{overpic}
    \end{minipage}

    \caption{\textbf{A:} Empirical model for estimating the optimal
    \textit{spectral tolerance} ($\tau$) from the identification SNR.
    The model is a second-order polynomial fitted using a least-squares
    criterion. \textbf{B:} Synthesis error versus crop ratio for the synthetic dataset at an SNR of 20~dB. The selected tolerance, $\tau=0.1$, exceeds the model estimate $\tau^\star\approx0.0486$ from \eqref{eq:tau_model}, causing responses to be overcropped. Further truncation can nevertheless decrease the synthesis error because of the denoising effect reported in \cite{Ratnarajah2022}.}
    \label{fig:tau_mse_combined}
\end{figure}




\section{Results}
\label{sec:results}

\paragraph{Hyperparameter selection. }

Table~\ref{fig:hyperparam_SNR40} summarizes the main trends. Except for the unsuitable $\ell_0$ pseudo-norm, the choice of $p$ has a comparatively small influence. The larger $p$ values are slightly more conservative, and $p=\infty$ performs consistently well, while the evaluation of the corresponding norm reduces to a maximum operation. This agrees with the use of $\ell_\infty$ norm spectral constraints for room-response shortening \cite{Mei2009}.

The tolerance $\tau$ controls the crop much more strongly and its optimum varies with SNR. For the synthetic dataset, at each SNR, $\tau^\star$ is selected as the tested tolerance whose average crop ratio is closest to the known target $\varepsilon=0.2$. A quadratic least-squares fit to the resulting values of $\tau^\star$---Fig.~\ref{fig:tau_mse_combined}A---yields the empirical mapping: 
\begin{equation}
    \tau^\star \approx 10^{q(\rho)/10},\qquad
    q(\rho)=-4.1123-0.5210\,\rho+0.0035\,\rho^2 ,
    \label{eq:tau_model}
\end{equation}
where $\rho$ is the SNR in dB. We therefore use $p=\infty$ and \eqref{eq:tau_model} in the remaining experiments.

\paragraph{Comparison with energy criteria. }

Table~\ref{tab:comparison} compares the performance of the three algorithms on the controlled synthetic dataset. \textsc{Miracle} is consistently conservative and removes almost no leading delay. SWED removes more samples but severely overcrops, producing much larger synthesis errors. 2ZeC lies between these extremes: it approaches the ideal ratio as SNR increases while preserving the rendered signal. At 50~dB, it retains 19.2\% of the samples, close to the ideal 20\%, with negligible MSE. Its delay reduction is comparable to SWED at moderate and high SNR, indicating that the alternating two-sided search removes leading redundancy without sacrificing the relevant response.

\begin{table}[t]
\centering
\small
\setlength{\tabcolsep}{4.5pt}
\caption{Synthetic-data comparison across SNR levels. Lower delay and crop ratios indicate stronger reduction, while MSE quantifies the resulting synthesis distortion.}
\label{tab:comparison}
\begin{tabular}{llccccc}
\toprule
& & \multicolumn{5}{c}{SNR [dB]} \\
\cmidrule(lr){3-7}
Method & Metric & 10 & 20 & 30 & 40 & 50 \\
\midrule
\multirow{3}{*}{2ZeC}
    & Delay         & 0.875 & 0.865 & 0.834 & 0.804 & 0.796 \\
    & $\varepsilon$ & 0.561 & 0.543 & 0.405 & 0.246 & 0.192 \\
    & MSE            & $3.09{\times}10^{-2}$
                     & $3.10{\times}10^{-3}$
                     & $3.00{\times}10^{-4}$
                     & $<10^{-4}$
                     & $<10^{-4}$ \\
\midrule
\multirow{3}{*}{SWED}
    & Delay         & 0.746 & 0.765 & 0.791 & 0.796 & 0.799 \\
    & $\varepsilon$ & 0.041 & 0.125 & 0.162 & 0.174 & 0.180 \\
    & MSE            & $4.27{\times}10^{-1}$
                     & $2.56{\times}10^{-1}$
                     & $1.48{\times}10^{-1}$
                     & $1.23{\times}10^{-1}$
                     & $1.11{\times}10^{-1}$ \\
\midrule
\multirow{3}{*}{\textsc{Miracle}}
    & Delay         & 0.998 & 0.998 & 0.998 & 0.998 & 0.998 \\
    & $\varepsilon$ & 0.988 & 0.900 & 0.590 & 0.583 & 0.583 \\
    & MSE            & $4.43{\times}10^{-2}$
                     & $4.00{\times}10^{-3}$
                     & $4.00{\times}10^{-4}$
                     & $3.00{\times}10^{-4}$
                     & $2.00{\times}10^{-4}$ \\
\bottomrule
\end{tabular}
\end{table}

\begin{figure}[!b]
    \centering

    \begin{minipage}[c]{0.48\textwidth}
        \centering

        \begin{overpic}[width=\linewidth]{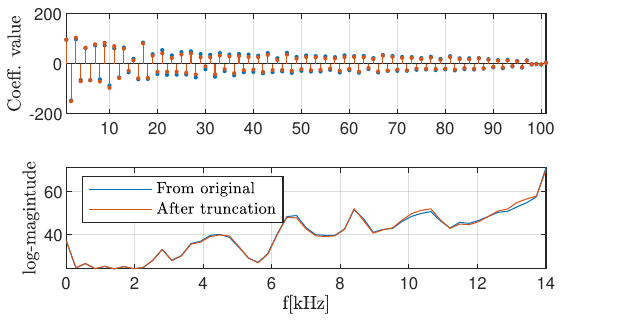}
            \put(89,58){\makebox(0,0)[tr]{\colorbox{white}{\textbf{\large A}}}}
        \end{overpic}

        \vspace{0.8em}

        \begin{overpic}[width=\linewidth]{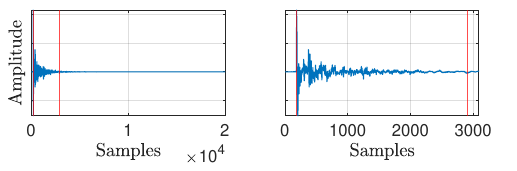}
            \put(94,40){\makebox(0,0)[tr]{\colorbox{white}{\textbf{\large B}}}}
        \end{overpic}
    \end{minipage}
    \hfill
    \begin{minipage}[c]{0.48\textwidth}
        \centering

        \begin{overpic}[width=\linewidth]{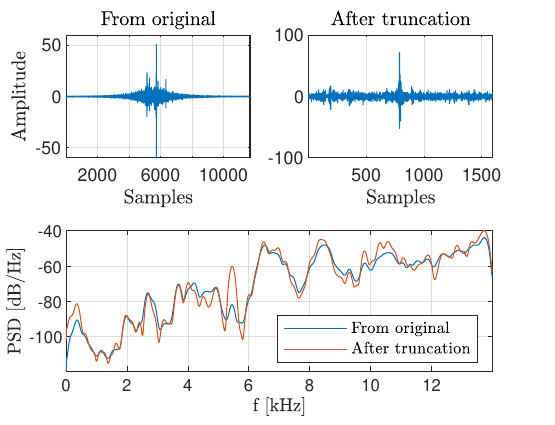}
            \put(90,81){\makebox(0,0)[tr]{\colorbox{white}{\textbf{\large C}}}}
        \end{overpic}
    \end{minipage}

    \caption{Effect of 2ZeC truncation on room-response equalization.
    \textbf{A:} LPC-based room-response equalizers obtained from the original and cropped RIRs. The equalizer coefficients and frequency responses are barely affected by truncation.
    \textbf{B:} Example of RIR truncation from the dEchorate dataset \cite{dEchorateDataset}, with crop ratio $\varepsilon \approx 0.14$. The right panel shows a detailed view of the retained response.
    \textbf{C:} Room equalization filters obtained from the original dEchorate RIR and its 2ZeC-truncated version. Truncation largely preserves the inverse-filter behavior.} 
    \label{fig:RIR_equalization_effects}
\end{figure}

\paragraph{Room-response equalization. }

RRE requires inverse filters that are accurate but sufficiently short and robust for causal implementation \cite{Cecchi2018}. We test whether 2ZeC can shorten measured RIRs without materially altering two representative inversions: an LPC-based minimum-phase equalizer \cite{Mourjopoulos1991} and a direct frequency-domain (Kirkeby) inverse \cite{kirkeby1999digital}. Shorter and more regularized inverse filters can also reduce sensitivity to narrow response notches and measurement position \cite{Mertins2010}.

Across the dEchorate dataset, 2ZeC retains on average $\varepsilon=0.24$ of each RIR, with an average delay-aligned synthesis MSE of
$1.38\times10^{-5}$ relative to the full-response outputs. 
Fig.~\ref{fig:RIR_equalization_effects}A shows that the fixed-order LPC equalizer is practically unchanged, while the shortened RIR is easier to store and process. Fig.~\ref{fig:RIR_equalization_effects}B illustrates the removal of both noise tails. For the Kirkeby inverse (Fig.~\ref{fig:RIR_equalization_effects}C), preprocessing reduces a representative delay from about 200 to 28~ms and considerably shortens the filter while largely preserving its magnitude response. Thus, the crop provides useful memory and latency savings before inversion rather than replacing the regularization normally required by RRE.

\section{Conclusion}
\label{sec:conclusion}

2ZeC uses spectral shape rather than temporal energy to decide which edge samples are dispensable. The experiments indicate that this criterion provides a better length--accuracy compromise than the two energy baselines, while the coarse-to-fine, stride-halving search keeps the cost moderate and the left-first alternating strategy reduces delay. The method is intentionally limited to support estimation: it does not denoise samples retained inside the selected interval, and aggressive tolerances may reduce stopband attenuation. Its principal sensitivity is \textit{spectral tolerance} $\tau$; the empirical SNR model in \eqref{eq:tau_model} is useful for the tested data but should be validated on broader IR classes and noise conditions.

In summary, 2ZeC is a simple, system-independent preprocessing method for measured or generated IRs. With $p=\infty$, it efficiently identifies short two-sided crops that preserve the magnitude spectrum, outperforms cumulative- and sliding-window-energy rules in controlled tests, and provides substantial memory and latency reductions in room-response equalization. The accompanying MATLAB and Python implementations---\url{https://github.com/fermarcosmac/2ZeC.git}---facilitate integration into modeling, rendering, and inversion pipelines.

\section*{Acknowledgment}
This work was supported by grant FPU23/00360 (\textit{Formación de Profesorado Universitario} 2023) funded by the Spanish Ministry of Science, Innovation and Universities. 

\bibliographystyle{IEEEtran}
\bibliography{refs}

@inproceedings{Ratnarajah2022,
   author = {Anton Ratnarajah and Shi Xiong Zhang and Meng Yu and Zhenyu Tang and Dinesh Manocha and Dong Yu},
   doi = {10.1109/ICASSP43922.2022.9747846},
   isbn = {9781665405409},
   issn = {15206149},
   booktitle = {Proc. IEEE Int. Conf. on Acoustics, Speech and Signal Processing (ICASSP)},
   pages = {571-575},
   title = {{FAST-RIR}: FAST NEURAL DIFFUSE ROOM IMPULSE RESPONSE GENERATOR},
   year = {2022},
}

@article{Yu2021,
   author = {Wangyang Yu and W. Bastiaan Kleijn},
   doi = {10.1109/TASLP.2020.3043115},
   issn = {23299304},
   journal = {IEEE/ACM Trans. Audio Speech and Language Processing},
   pages = {436-447},
   publisher = {Institute of Electrical and Electronics Engineers Inc.},
   title = {Room Acoustical Parameter Estimation from Room Impulse Responses Using Deep Neural Networks},
   volume = {29},
   year = {2021},
}

@article{Schroeder1979,
   author = {M. R. Schroeder},
   doi = {10.1121/1.383103},
   issn = {0001-4966},
   issue = {2},
   journal = {Journal of the Acoustical Society of America},
   month = {Aug.},
   pages = {497-500},
   publisher = {Acoustical Society of America (ASA)},
   title = {Integrated-impulse method measuring sound decay without using impulses},
   volume = {66},
   year = {1979},
}

@inproceedings{Carini2019,
   author = {Alberto Carini and Simone Orcioni and Stefania Cecchi},
   doi = {10.23919/EUSIPCO.2019.8902542},
   isbn = {9789082797039},
   issn = {22195491},
   booktitle = {European Signal Processing Conference},
   month = {Sept.},
   publisher = {European Signal Processing Conference, EUSIPCO},
   title = {On room impulse response measurement using orthogonal periodic sequences},
   volume = {},
   year = {2019},
}

@article{Novak2015,
   author = {Antonin Novak and Laurent Simon and Pierrick Lotton},
   doi = {10.17743/jaes.2015.0071ï},
   issue = {10},
   journal = {Journal of the Audio Engineering Society},
   pages = {786-798},
   title = {Synchronized Swept-Sine: Theory, Application, and Implementation},
   volume = {63},
   year = {2015},
}

@article{Shamsi2023,
   author = {Mahdi Shamsi and Soosan Beheshti},
   doi = {10.1109/ACCESS.2023.3321794},
   issn = {21693536},
   journal = {IEEE Access},
   pages = {113885-113899},
   publisher = {Institute of Electrical and Electronics Engineers Inc.},
   title = {Relative Entropy ({RE})-Based {LTI} System Modeling Equipped With Simultaneous Time Delay Estimation and Online Modeling},
   volume = {11},
   year = {2023},
}

@article{Nakahara2022,
   author = {Yuki Nakahara and Yohei Iiyama and Yusuke Ikeda and Yutaka Kaneda},
   doi = {10.17743/jaes.2021.0048},
   issn = {15494950},
   issue = {1-2},
   journal = {Journal of the Audio Engineering Society},
   month = {Jan.-Feb.},
   pages = {24-35},
   publisher = {Audio Engineering Society},
   title = {Shortest Impulse Response Measurement Signal That Realizes Constant Normalized Noise Power in All Frequency Bands},
   volume = {70},
   year = {2022},
}

@article{JLBM2018,
   author = {J. L. Blanco-Murillo and V. Yagüe-Jiménez},
   doi = {10.1007/s11045-017-0535-3},
   issn = {15730824},
   issue = {4},
   journal = {Multidimensional Systems and Signal Processing},
   month = {Oct.},
   pages = {1861-1893},
   publisher = {Springer New York LLC},
   title = {A method for informed selection of memory-length and nonlinearity-order parameters in {Volterra–Wiener} systems from exponential sweep excitations},
   volume = {29},
   year = {2018},
}

@article{MIRACLEDataset,
   author = {Adam Kujawski and Art J R Pelling and Ennes Sarradj},
   doi = {10.14279/depositonce-20106},
   title = {{MIRACLE}---Microphone Array Impulse Response Dataset for Acoustic Learning},
   journal = {EURASIP J. Audio, Speech, and Music Proc.},
   year    = {2024},
   number  = {1},
   pages   = {32},
   doi     = {10.1186/s13636-024-00352-8}
}

@article{SONICOMDataset,
   author = {Isaac Engel and Rapolas Daugintis and Thibault Vicente and Aidan O.T. Hogg and Johan Pauwels and Arnaud J. Tournier and Lorenzo Picinali},
   doi = {10.17743/jaes.2022.0066},
   issn = {15494950},
   issue = {5},
   journal = {Journal of the Audio Engineering Society},
   month = {May},
   pages = {241-253},
   publisher = {Audio Engineering Society},
   title = {The {SONICOM HRTF} Dataset},
   volume = {71},
   year = {2023},
}

@article{Cecchi2018,
   author = {Stefania Cecchi and Alberto Carini and Sascha Spors},
   doi = {10.3390/app8010016},
   issn = {20763417},
   issue = {1},
   journal = {Applied Sciences},
   month = {Dec.},
   publisher = {MDPI AG},
   title = {Room response equalization---A review},
   volume = {8},
   year = {2018}
}

@article{dEchorateDataset,
   author = {Diego {Di Carlo} and Pinchas Tandeitnik and Cedrić Foy and Nancy Bertin and Antoine Deleforge and Sharon Gannot},
   doi = {10.1186/s13636-021-00229-0},
   issn = {16874722},
   issue = {1},
   journal = {EURASIP J. Audio, Speech, and Music Proc.},
   month = {Dec.},
   publisher = {Springer Science and Business Media Deutschland GmbH},
   title = {{dEchorate}: a calibrated room impulse response dataset for echo-aware signal processing},
   volume = {2021},
   year = {2021},
}

@article{Mourjopoulos1991,
   author = {J. Mourjopoulos and M. A. Paraskevas},
   doi = {10.1016/0022-460X(91)90764-B},
   issn = {0022-460X},
   issue = {2},
   journal = {Journal of Sound and Vibration},
   month = {Apr.},
   pages = {281-302},
   publisher = {Academic Press},
   title = {Pole and zero modeling of room transfer functions},
   volume = {146},
   year = {1991},
}

@INPROCEEDINGS{Mei2009,
  author={Mei, Tiemin and Mertins, Alfred and Kallinger, Markus},
  booktitle={Int. Conf. Digital Sig. Pro.}, 
  title={Room impulse response reshaping/shortening based on least mean squares optimization with infinity norm constraint}, 
  year={2009},
  doi={10.1109/ICDSP.2009.5201237}}

@ARTICLE{Mertins2010,
  author={Mertins, Alfred and Mei, Tiemin and Kallinger, Markus},
  journal={IEEE Trans. Audio, Speech, and Language Proc.}, 
  title={Room Impulse Response Shortening/Reshaping With Infinity- and $p$-Norm Optimization}, 
  year={2010},
  volume={18},
  number={2},
  pages={249-259},
  doi={10.1109/TASL.2009.2025789}}

@article{Rebillat2011,
title = {Identification of cascade of {Hammerstein} models for the description of nonlinearities in vibrating devices},
journal = {Journal of Sound and Vibration},
volume = {330},
number = {5},
pages = {1018-1038},
year = {2011},
issn = {0022-460X},
doi = {https://doi.org/10.1016/j.jsv.2010.09.012},
author = {Marc Rébillat and Romain Hennequin and Etienne Corteel and Brian F.G. Katz},
}

@INPROCEEDINGS{Sundstrom2024,
  author={Sundström, David and Elvander, Filip and Jakobsson, Andreas},
  booktitle={Proc. IEEE Int. Conf. Acoustics, Speech and Signal Processing (ICASSP)}, 
  title={Estimation of Impulse Responses for a Moving Source Using Optimal Transport Regularization}, 
  year={2024},
  volume={},
  number={},
  pages={921-925},
  doi={10.1109/ICASSP48485.2024.10446838}}

@ARTICLE{Huang2023,
  author={Huang, Gongping and Benesty, Jacob and Chen, Jingdong},
  journal={IEEE Sig. Proc. Letters}, 
  title={Dimensionality Reduction of Room Acoustic Impulse Responses and Applications to System Identification}, 
  year={2023},
  volume={30},
  number={},
  pages={1107-1111},
  doi={10.1109/LSP.2023.3306619}}

@article{kirkeby1999digital,
  author    = {Kirkeby, Ole and Nelson, Philip A.},
  title     = {Digital filter design for inversion problems in sound reproduction},
  journal   = {Journal of the Audio Engineering Society},
  year      = {1999},
  volume    = {47},
  number    = {7/8},
  pages     = {583--595}
}

@INPROCEEDINGS{10887566,
  author={Albarracín Sánchez, Juan Camilo and Comanducci, Luca and Pezzoli, Mirco and Antonacci, Fabio},
  booktitle={Proc. IEEE Int. Conf. Acoustics, Speech and Signal Processing (ICASSP)}, 
  title={Towards {HRTF} Personalization using Denoising Diffusion Models}, 
  year={2025},
  volume={},
  number={},
  pages={1-5},
  doi={10.1109/ICASSP49660.2025.10887566}}

\end{document}